%% file: arxiv.tex
\documentclass[sigconf,nonacm,9pt]{acmart}
\newcommand{\systemname}{Retrobench}

\begin{document}
\title[When Do Library Optimizations Speed Up Applications?]{When Do Library Optimizations Speed Up Applications? A~Historical Study with \systemname{}}
\author{Amin Rezaei}
\authornote{Equal contribution.}
\affiliation{\institution{Invariant Tech Inc.}\city{}\country{}}
\email{amin@invariant.sh}
\author{Pouya Parsa}
\authornotemark[\value{footnote}]
\affiliation{\institution{University of Minnesota}\city{}\country{}}
\email{parsa025@umn.edu}
\input{sections/manuscript}
\end{document}

%% file: sections/manuscript.tex
\newcommand{\tablenote}[1]{\par\smallskip{\footnotesize\raggedright #1\par}}

\begin{abstract}
Microbenchmarks of individual operations often provide the only timings available to a library maintainer before release. A change elsewhere in the library can slow an application without affecting those measurements or drawing attention in the release notes. Even when a project benchmarks an entire application, an upgrade can \textbf{speed up one caller and slow another}. Each additional workload takes time to run on every commit and must be maintained as the library evolves.

\systemname{} supports continuous and historical benchmarking. It archives tested builds so that maintainers can \textbf{run new workloads on earlier revisions}. We studied 4,567 recorded revisions of 26 middleware libraries under more than 800 workload conditions. A change to Badger's write-ahead log, described in terms of disk usage, reduced the time to apply 16 Bitcoin blocks by 74.8\%. Two read-only workloads on the same index changed by less than 0.5\%. In a separate workload of reads and updates, the time saving fell \textbf{from 66.2\% under the historical defaults to 4.3\%} when both revisions used asynchronous writes.

We compared the time saved on an individual operation with the time saved on the \textbf{complete application workload}. In Parquet, integer decoding took 13.8\% less time, yet the time to read a column changed by less than 0.01\%. In redb, faster savepoint restoration sped up a complete rollback by a factor of 1.53 to 15.83. Replaying both revisions lets maintainers evaluate an upgrade under the workload and guarantees of the application that will use it.
\end{abstract}

\maketitle

\input{sections/introduction}
\input{sections/system}
\input{sections/methodology}
\input{sections/stability}

\input{sections/history-evidence}
\input{sections/claim-evidence}
\input{sections/callers}
\input{sections/implications}
\input{sections/related}
\input{sections/conclusion}

\bibliographystyle{ACM-Reference-Format}
\bibliography{references}

\newpage
\section*{Generative AI Usage}
We used OpenAI Codex to generate and audit benchmark adapters, as well as to assist in the design and implementation of our campaign controller and benchmarking interfaces. The generated outputs were reviewed and validated by the authors. AI assistance was also used in preparing the manuscript text and figures.

\clearpage

%% file: sections/introduction.tex
\section{Introduction}

Library maintainers often benchmark individual operations when evaluating a release. An application using the library, which we call a \emph{caller}, depends on \textbf{how long its complete workload takes}. For example, a database benchmark can measure the cost of creating an iterator and moving it to the first row. A service that retrieves one row also opens a transaction, reads the value and closes the transaction. Reducing the cost of iterator setup may therefore have little effect on the service. A change to transaction handling can also slow the service while the iterator benchmark remains stable. Studies comparing application workloads with microbenchmarks have found differences even in the functions they exercise~\cite{callgraphs,proxy}.

A benchmark of an entire application raises a related question. Which callers does that application represent? An HTTP/2 proxy compresses the headers it sends and decodes the headers it receives. A table index can make repeated header fields easier for the sender to find while adding work for the receiver, which must maintain its own index. The cost also depends on connection lifetime. A sender that reuses a connection creates the index once for many requests. A sender that opens a connection for each request creates it each time. Storage applications likewise differ in the fraction of requests that update a key and in how often they revisit the same keys~\cite{atikoglu,cao}.

Maintaining representative workloads requires inputs, expected results and configurations that remain meaningful as the library changes. Execution time alone can limit what a project tests on every commit. In a study of ten Java and Go libraries, one run of a project's microbenchmark suite took between 11 minutes and nearly nine hours~\cite{microbenchsuites}. Moreover, some workloads become known only after release. A user may report a slowdown months later for a sequence of operations the maintainers have never tested. The recorded timings for earlier releases then provide no baseline for that sequence.

Continuous benchmarking records the performance of a fixed workload at successive commits, allowing maintainers to investigate changes over time~\cite{continuous,mongo}. YCSB lets one driver vary the mix of operations across storage engines~\cite{ycsb}. Airspeed Velocity supports adding benchmarks retrospectively and caching builds~\cite{asv}. To investigate a newly reported slowdown, however, a maintainer needs to recover both the old executable and the meaning of each call. An earlier release may require a different compiler or a different way to open a transaction. If adapting the benchmark changes when a write is acknowledged, the two measurements describe different services.

\begin{figure*}[t]
\centering
\includegraphics[width=\textwidth,trim=15bp 15bp 15bp 15bp,clip]{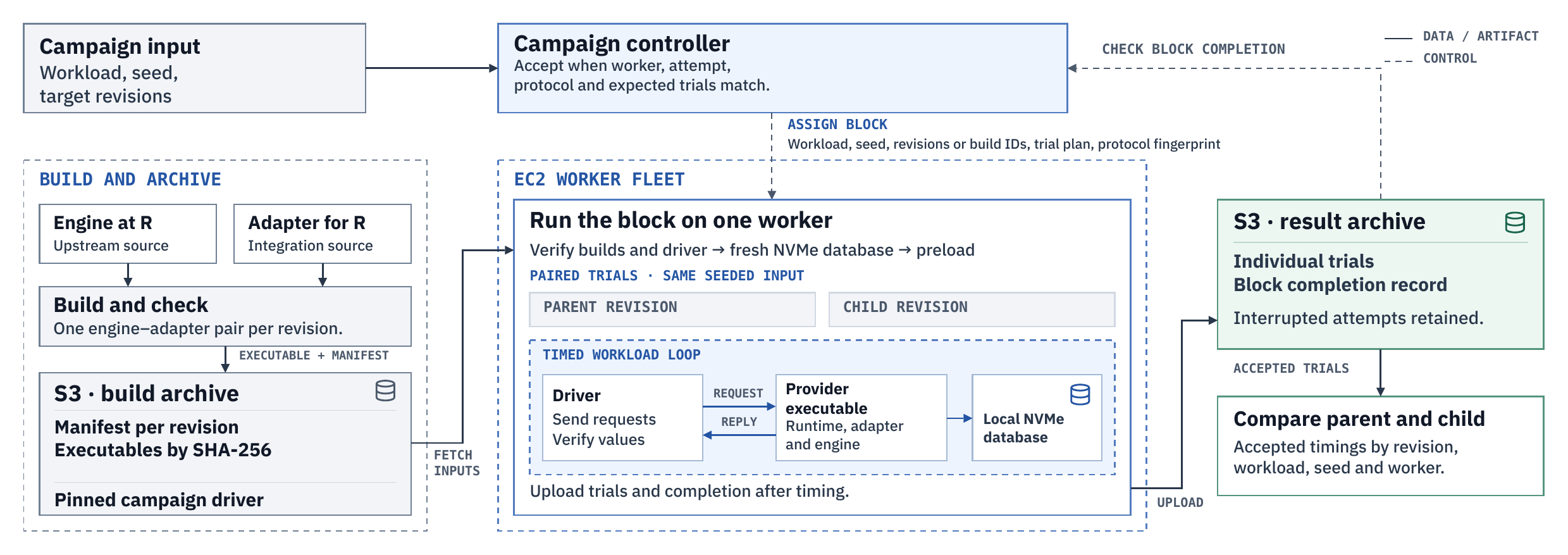}
\caption{Eval runs both revisions on one EC2 worker and archives the paired trials in S3.}
\Description{A builder archives a checked engine and adapter for each revision. The controller assigns a workload and seed to a worker, which fetches the builds and preloads a fresh database on local NVMe. The worker times the driver and provider, then uploads trials and a completion record. The controller checks the block before its timings enter the comparison.}
\label{fig:eval}
\end{figure*}

\systemname{} separates the workload from the code that invokes a particular library revision (Figure~\ref{fig:eval}). A workload driver specifies the sequence of calls, their inputs and expected outputs, and the interval to time. For each storage revision, \systemname{} builds the engine together with an \emph{adapter} that implements these calls through the engine's own interface. For example, the driver selects a key to update and decides when to read it back. The adapter determines how to open and commit the transaction. This separation lets a maintainer vary the fraction of reads and writes while preserving the transaction behavior of each historical revision.

Our first contribution is a framework for \textbf{replaying new workloads on archived builds}. Its Forge component processes commits from oldest to newest. At each commit it tests the last working adapter and build commands, repairing or generating them when the library changes. The archive identifies the adapter and build used for each revision. After our original storage experiments, we added a workload with 80\% reads and 20\% updates. All 196 archived executables supported those operations, so the new experiment required no rebuild. A continuous integration (CI) system can extend the archive as commits arrive and compare each revision with its parent on a saved workload.

Our second contribution is an \textbf{empirical study of 26 middleware libraries} across 4,567 recorded revisions and more than 800 workload conditions. Badger's maintainers described a redesign of its write-ahead log in terms of disk usage~\cite{badgerwal}. In our measurements, the change reduced the time to apply 16 Bitcoin blocks by 74.8\%, while two read-only workloads changed by less than 0.5\%. We also matched commits whose titles mentioned performance with nearby commits from the same projects. Across the 17 completed pairs and two single-key workloads, the median absolute change in elapsed time was 0.25\% for commits that mentioned performance and 0.36\% for the comparison commits.

For changes that explicitly optimized an operation, we measured both that operation and the application work required to use its result. In Parquet, faster integer decoding had little effect on the time to open a file and read the affected column. In redb, faster savepoint restoration reduced the time to roll back committed writes in every setting we tested. These comparisons establish what fraction of the application's running time an upgrade can recover for a given workload.

Historical measurements can also distinguish changes that appear together in a release. The Protobuf release we studied took longer to encode an image descriptor and less time to decode it. Testing consecutive commits showed that reserving memory for decoding improved both operations. The largest increase in encoding time occurred at a different commit, which a maintainer could investigate separately. In Badger, the distinction concerned configuration. Running both revisions with asynchronous writes showed how much of the apparent gain under historical defaults depended on a change in durability.

\begin{description}
\item[RQ1.] How well do project descriptions identify upgrades that change a caller's running time (Section~\ref{sec:history})?
\item[RQ2.] How much time does an optimized operation save on the complete workload (Section~\ref{sec:claim-evidence})?
\item[RQ3.] Why can the same upgrade speed up one workload and slow another (Section~\ref{sec:data})?
\end{description}

%% file: sections/system.tex
\section{The \systemname{} framework}
\label{sec:system}

Eval schedules trials, adapters translate workload operations into library calls, and Forge tests those adapters across revisions. Together they let a maintainer change the workload while preserving each revision's implementation.

\begin{figure*}[t]
\centering
\includegraphics[width=\textwidth,trim=9bp 9bp 9bp 9bp,clip]{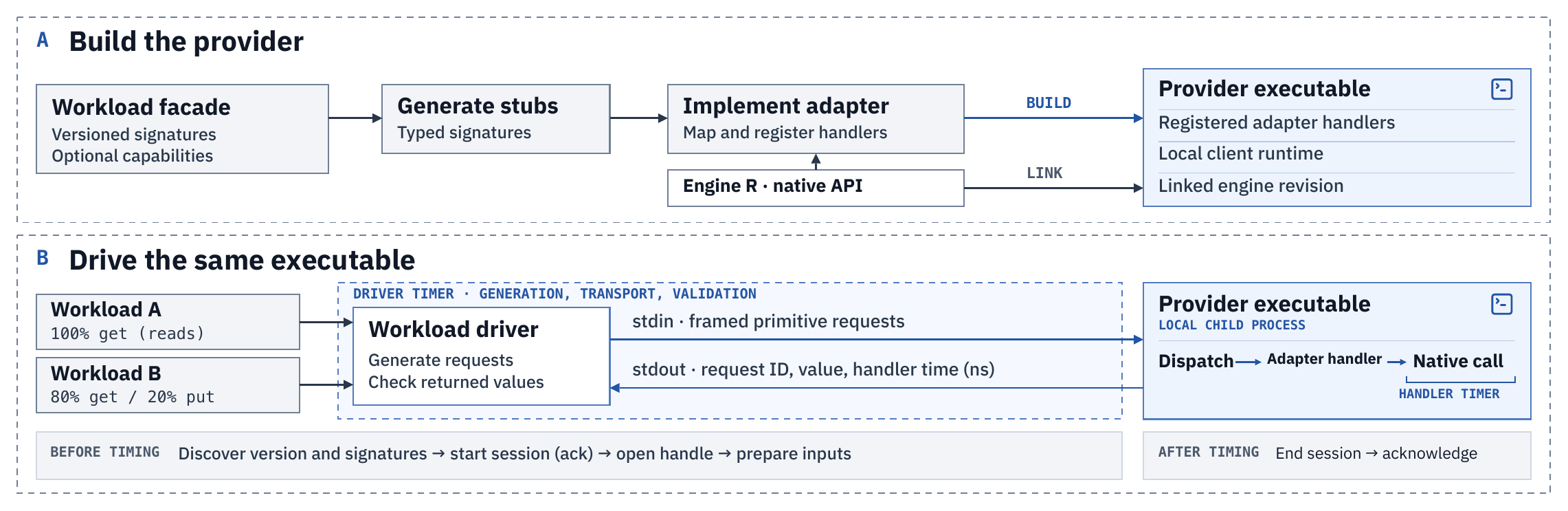}
\caption{One adapter lets the driver run read-only and mixed workloads on the same library revision.}
\Description{Panel A shows how generated stubs, native handlers and the engine become a provider executable. In panel B a driver sends primitive operations to that local process on standard input. Replies carry the request ID, returned value and handler time. The driver times the full request loop and checks the replies.}
\label{fig:adapters}
\end{figure*}

\subsection{Eval runs workloads on archived revisions}

Eval builds each storage revision with its adapter and archives the tested executable, build record and workload driver in Amazon S3 (Figure~\ref{fig:eval}). Workers verify the downloaded executable against the SHA-256 hash in the build record.

The controller assigns each EC2 instance (a \emph{worker}) a \emph{block} of trials. For a paired comparison, one worker runs both revisions on the same input, loading a fresh database on local NVMe storage before each trial. We tested one full-size trial on a Spot instance before requesting 16 workers.

The worker uploads its trials to S3. Before accepting a block, the controller checks the worker, attempt identifier, protocol and expected trials. If execution stops early, S3 retains the partial records and another worker repeats the block. Analysts retrieve accepted timings by revision, workload, seed and worker.

We later ran a new mix of 80\% reads and 20\% updates on \textbf{all 196 archived storage executables without rebuilding}. In CI, the controller can likewise test an incoming revision against its parent.

\subsection{Adapters expose the operations a caller needs}

A \emph{facade} is a versioned interface for a family of systems. The key-value facade requires \texttt{open}, \texttt{get}, \texttt{put} and \texttt{delete}. Opening a store takes configuration bytes and returns an opaque handle. Keys and values are byte strings. Prefix scans are optional. A compression facade operates on buffers.

A developer generates function signatures from the facade definition, implements the functions for the library, and builds them with the engine and \systemname{} runtime into a single executable, the \emph{provider} (Figure~\ref{fig:adapters}A). The generator supports Go, Rust, Python and C. In the redb adapter, \texttt{put} opens a write transaction, sets \texttt{Durability::None}, inserts one key and commits before replying. The adapter thus determines \textbf{which durability guarantee the caller receives}.

The driver reads the provider's list of supported operations, opens a session and loads records with known values (Figure~\ref{fig:adapters}B). Requests go to the provider's standard input. Each reply on standard output gives the request identifier, the result and the handler time in nanoseconds. The driver checks the result and measures the whole loop, including request generation, local communication and validation.

A workload that needs an additional operation, such as advancing an iterator, requires a build that exposes it. Eval can also run a benchmark directly in the library process. Our decoder benchmark uses a fixed compiler and inputs, supplies both revisions with bytes from the parent revision's encoder and checks the decoded output.

\subsection{Forge carries an adapter through library history}

\begin{figure*}[t]
\centering
\includegraphics[width=\textwidth,trim=10bp 11bp 22bp 12bp,clip]{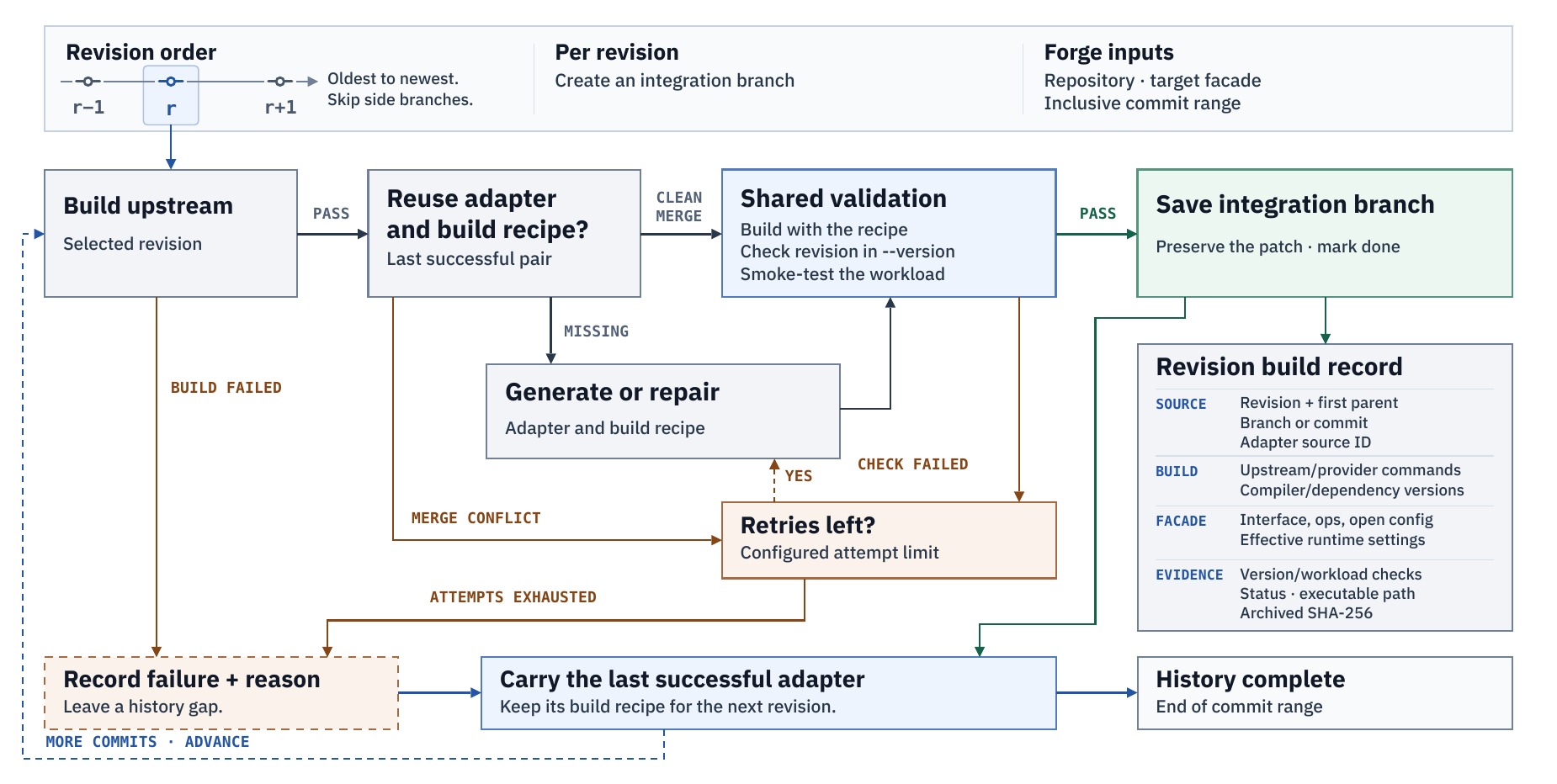}
\caption{Forge tests the adapter at each revision and repairs it when necessary.}
\Description{Forge checks each upstream build and tries the last successful adapter and build commands. It generates a missing adapter or retries a failed integration at the same revision, up to a fixed limit. Passing the build, version and workload checks saves the integration and its build record. An upstream build failure or exhausted retries leaves a gap in the history.}
\label{fig:forge}
\end{figure*}

For a selected facade, Forge processes a sequence of commits from oldest to newest, following the first parent at merges (Figure~\ref{fig:forge}). After verifying that the library builds, Forge applies the last working adapter and build commands on a separate branch. When no adapter is available, Forge uses a coding agent based on a large language model to implement the facade using that revision's library interface. In this study, we used OpenAI Codex as the agent.

Each candidate must compile, report the expected commit with \texttt{--version} and pass a short workload. The key-value test writes known records and reads them back. A conflict or failed check triggers \textbf{repair at the same revision}. Forge saves each successful integration. If the library cannot build or retries are exhausted, Forge records the failure and advances with the last working adapter.

The executable hash links each timing to its source, first parent, build commands, dependencies and test results. The saved engine and adapter source preserve the effective settings. Badger switched from synchronous writes at revision 1079 to asynchronous writes at 1080. The archive let us test both revisions under the same write policy (Section~\ref{sec:data}).

We built Badger and Pebble from their integration branches with the recorded Go toolchain when required. One adapter used synchronous writes for all 529 bbolt revisions. A Rust bridge served all 222 redb revisions, using a saved adapter from another revision where necessary. We tested each executable on a fresh database with both reads and updates before archiving it.

After testing, we audited the generated adapter code with assistance from Codex. We also checked whether the adapter or compiler changed between the revisions we compared. In 180 of the 192 pairs we examined, both revisions used the same adapter and compiler. At 100 Badger and Pebble revisions, we compared existing Go files in the upstream repository with their counterparts on the integration branch. Badger 1036 was the only revision with a material difference. Comparisons with either neighbor therefore include that integration change.

%% file: sections/methodology.tex
\section{Study design and measurement}
\label{sec:method}

\subsection{Libraries and revision selection}

We first measured one workload across four embedded key-value stores, then compared several workloads over shorter sequences of revisions around known changes. Experiments on other middleware libraries extended the study to additional operations and inputs. They included comparisons between releases, commits selected from their descriptions before timing, controlled changes to input data, and repetitions on new instances and random seeds. We report the eligible revisions and the unit of observation for each experiment.

\begin{table*}[t]
\centering
\caption{Library revisions and workload conditions in twelve EC2 campaigns.}
\label{tab:inventory}
\input{sections/library-rows}
\tablenote{Rev. counts distinct revisions across all twelve campaigns. Broad and Focused count distinct conditions in the four broad and eight follow-up campaigns. A condition fixes the operation and parameters such as layout or cache budget. Repeating it with a new seed or revision counts once per column. A condition may occur in both.}
\end{table*}

\paragraph{Storage histories.}
The initial study covered 964 Badger, 2,345 Pebble, 529 bbolt and 222 redb revisions. We number commits in the order in which they appear on each repository's first-parent path. A comparison between adjacent commits requires coverage of both the commit and its immediate parent.

To compare workloads, we selected 50 consecutive revisions in each Go engine and 100 in redb. We ran five workloads initially and later added a sixth using the archived builds. Selecting revisions around known changes allows comparison of workloads at the same upgrade. Estimating how frequently such differences occur requires a separate sample (Section~\ref{sec:history}).

\paragraph{Study coverage.}
The four storage histories cover 4,060 revisions and the cross-library experiments in Table~\ref{tab:inventory} cover 1,064. Matching library and revision identifiers finds 557 revisions in both sets, giving \textbf{4,567 distinct recorded revisions across 26 libraries}. This coverage count excludes the Pebble revision that timed out.

The cross-library experiments produced 255,048 validated trial records. Within each library, a workload condition specifies the operation and its parameters. Some conditions appear in both columns of Table~\ref{tab:inventory}. Summing the larger count in each row therefore gives a lower bound of 807 distinct conditions. The revision count uses the commit identifiers and release tags recorded by each benchmark.

\paragraph{Revision selection and incomplete measurements.}
A release comparison includes every commit between the two releases. Where possible, we tested proposed explanations by comparing an individual patch with its parent. To assess performance claims, we selected commits by their titles before timing them. We matched each to a nearby commit with the same compilers and the same pattern of adapter changes. Of 19 matched pairs, 17 completed both workloads at full size. In the other two, the historical client reached its capacity limit while loading the database. We report the number of completed comparisons for each result.

\subsection{Workloads and performance measures}
\paragraph{Inputs and operations.}
The historical storage driver preloads 100,000 records of 1,000 bytes, then times 1,048,576 calls generated with seed 17. The mixed workload issues 523,611 reads and 524,965 updates. Each update changes an existing key. The adapter determines when the transaction commits. The read-only workload and those with 5\% and 20\% updates use the same scrambled Zipfian key distribution, in which a small fraction of keys receive many requests. An additional workload inserts new keys and reads recent ones. A read--modify--write workload issues a separate verified read before each update, using the same keys and values as the workload with equal reads and updates. These two calls provide no atomicity guarantee. For benchmarks that call the library directly, we specify the API, initial data and whether the caller reuses its state across requests. For example, decoder comparisons can hold both the compressed input and the decoded output fixed.

\paragraph{Timing and validation.}
For historical storage measurements, we start the timer after launching the process and loading the database. The measured interval includes request generation, local communication, engine operations and checks on the returned values. The native benchmarks time a specified loop or public API call directly. We compare revisions within each benchmark because these intervals measure different work. An accepted run must return the expected values, counts or hashes. HPACK decoders must reconstruct each header field in order. We check bitmap intersections against an independent calculation and, for a sample of approximate-search queries, measure recall against exhaustive search.

\paragraph{Estimating the change in elapsed time.}
In the initial storage measurements, the estimate for each build and workload is the median of three trials after one warm-up. In the paired experiments, \textbf{each EC2 instance runs both revisions on the same input}. We divide the time for the new revision $T_{i,1}$ by the time for the old revision $T_{i,0}$ on instance $i$. The reported percentage change is $100(\mathrm{median}_i(T_{i,1}/T_{i,0})-1)$. For experiments with several seeds, we combine log ratios within each instance before aggregating across instances, as specified for that experiment. This estimate can differ from the ratio of the two group medians. Each instance contributes one observation when we count how many ran faster or slower, regardless of the number of seeds or repetitions.

For preregistered comparisons, we used the effect threshold, exact sign or randomization test, and correction for multiple tests specified in advance. In our historical comparisons, a 1.05-fold change in time corresponds to at least 5\% more time or approximately 4.76\% less. We use this threshold to select changes for further measurement and report how the counts vary with the threshold. Smaller effects can still matter for frequently executed operations.

%% file: sections/library-rows.tex
\begin{tabular}{@{}lrrr@{\hspace{3em}}lrrr@{}}
\toprule Library & Rev. & Broad & Focused & Library & Rev. & Broad & Focused \\
\midrule
Badger~\cite{libbadger} & 159 & 19 & 61 & chi~\cite{libchi} & 32 & 6 & --- \\
bbolt~\cite{libbbolt} & 137 & 12 & 4 & Gorilla WebSocket~\cite{libwebsocket} & 32 & 6 & --- \\
Pebble~\cite{libpebble} & 125 & 16 & 4 & Go HPACK~\cite{libhpack} & 27 & --- & 12 \\
redb~\cite{libredb} & 202 & 35 & 46 & BigCache~\cite{libbigcache} & 32 & 6 & --- \\
LMDB~\cite{liblmdb} & 41 & 10 & --- & Ristretto~\cite{libristretto} & 16 & 5 & --- \\
LevelDB~\cite{libleveldb} & 25 & 20 & --- & HashiCorp LRU~\cite{liblru} & 3 & --- & 120 \\
RocksDB~\cite{librocksdb} & 9 & 10 & --- & Go Snappy~\cite{libsnappy} & 16 & 8 & 33 \\
SQLite~\cite{libsqlite} & 21 & 8 & --- & LZ4~\cite{liblz4} & 16 & 8 & --- \\
Parquet Go~\cite{libparquet} & 5 & --- & 18 & Zstandard~\cite{libzstd} & 10 & 8 & --- \\
Annoy~\cite{libannoy} & 25 & 18 & --- & Go Protobuf~\cite{libprotobuf} & 42 & 8 & 42 \\
HNSWlib~\cite{libhnsw} & 25 & 18 & --- & Go FlatBuffers~\cite{libflatbuffers} & 4 & 39 & --- \\
Google B-tree~\cite{libbtree} & 16 & 5 & --- & MessagePack~\cite{libmsgpack} & 16 & 8 & --- \\
RoaringBitmap~\cite{libroaring} & 12 & 9 & 264 & nlohmann/json~\cite{libnlohmann} & 16 & 8 & --- \\
\midrule
\multicolumn{4}{l}{26 libraries} & All libraries & 1,064 & 290 & 604 \\
\bottomrule
\end{tabular}

%% file: sections/stability.tex
\section{Repeatability of historical measurements}
\label{sec:stability}

\paragraph{Storage and processor settings.}
Each storage instance ran one benchmark at a time on local NVMe storage, with swap disabled. For both the long histories and the shorter storage experiments, the worker synchronized the filesystem, asked Linux to discard reclaimable file pages and directory and inode caches, and waited two seconds \emph{before loading the next database}. The timed reads therefore accessed a database the worker had just populated. The guest operating system could schedule the benchmark on either of its two logical CPUs. The Go runtime used one logical processor and could move between those CPUs. Workers requested the performance governor wherever Linux exposed a CPU frequency policy. None of the 16 redb instances exposed such a policy.

The decoder benchmark measured repeated calls on data already in memory. It prepared the input and reusable output buffer before timing and retained the file cache between calls. It used one Go runtime processor and allowed the operating system to schedule it on either assigned CPU. For each benchmark we record the operations timed, the preparation repeated between trials and the outputs checked.

\paragraph{Variation within and between instances.}
Sixteen newly allocated EC2 instances each ran one redb build five times on three workloads. On each instance we calculated the coefficient of variation (CV), the sample standard deviation divided by the mean. The median within-instance CV was 0.61\% for the workload with 50\% updates, 1.76\% with 5\% updates and 1.05\% for reads alone. The CV across the 16 instance medians was higher in each case, at 3.15\%, 3.76\% and 2.77\%, respectively. Timing the two revisions on different instances can therefore obscure a small change. When we timed both revisions of the redb page-freeing change on each of 12 instances, the mixed workload took between 7.7\% and 8.6\% longer on every instance.

Control runs at a fixed build provide a reference for ordinary timing variation. Across 68 redb control comparisons, the median absolute difference was 0.53\% and the 95th percentile was 4.50\%. The earlier single-run measurements of those pairs gave a median of 0.86\%. Scheduling and cache preparation both changed between these passes. For 78 FlatBuffers controls the median and 95th percentile were 0.02\% and 0.05\%, and for 120 cache request-time controls they were 0.50\% and 2.10\%. Six of 206 HPACK control comparisons crossed the 1.05-fold margin, all on the cost of an empty decoder context. A cutoff suitable for long storage jobs can miss repeatable small changes in another library, and timing a very short operation can give occasional large relative differences.

\begin{figure*}[t]
\centering
\includegraphics[width=\textwidth]{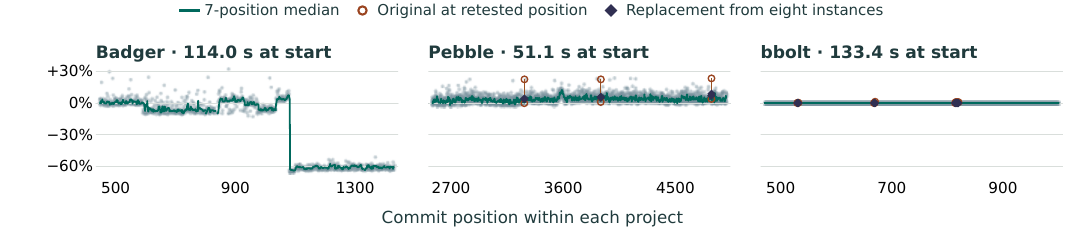}
\caption{Mixed-workload time fell in Badger and stayed nearly flat in bbolt. On retesting, Pebble's three largest local increases each fell below 0.5\% in magnitude.}
\Description{Badger falls roughly sixty percent. Pebble's isolated original peaks rise about twenty percent and the replayed points lie much lower. bbolt stays close to its initial time on this shared percentage scale.}
\label{fig:replayed-history}
\end{figure*}

\paragraph{Remeasuring apparent slowdowns.}
Figure~\ref{fig:replayed-history} shows elapsed time for the million-operation read/update workload relative to each engine's first measurement. The line is the median over the current revision and up to six preceding positions, using the new estimate wherever we retested a pair. The original bbolt medians spanned 1.25\%. Pebble's first and last measurements differed by 8.2\%. Comparing medians over the first and last 25, 50 or 100 measured positions gave smaller differences of 1.7\%, 0.8\% and 2.3\%, respectively. The first and last timings alone thus overstated the change over Pebble's history.

For both bbolt and Pebble we selected the three revisions whose timings exceeded those of neighboring revisions by the largest amount. Eight new EC2 instances tested each selected revision against its parent. Each ran both revisions four times, alternating their order and discarding the warm-up. For bbolt, the three median changes were each below 0.001\% in magnitude. For Pebble, the original increases ranged from 18.8\% to 22.6\%, but \textbf{all three repeated comparisons were within 0.5\% of the parent}. The paired changes were $-0.39$\%, $+0.23$\% and $+0.49$\%.

\input{sections/stability-intervention}

%% file: sections/stability-intervention.tex
\paragraph{Effects of the file cache and CPU placement.}
On 16 new \texttt{i4i.large} instances we varied two settings independently. After synchronizing the filesystem, we either retained the file cache or requested eviction. Both conditions included a two-second wait. We also allowed the process to run on either logical CPU or restricted it to one. Each instance ran all four combinations on the same Pebble build and million-operation mixed workload, the same in-memory Snappy decoder, and a sequential read of a 256\,MiB file previously loaded into the cache. We balanced both the order of the conditions and which condition preceded each one. After one warm-up cycle, we ran five cycles, launching a fresh process for each benchmark and reopening the file for each sequential read. We checked which file pages were in memory before reading and whether the guest could set CPU frequency.

\begin{table*}[t]
\centering
\caption{How cache eviction and CPU pinning changed elapsed time and run-to-run variation.}
\label{tab:os-controls}
\input{sections/stability-rows}
\tablenote{Cells give the median of 16 within-instance differences and its 97.87\% pointwise order-statistic interval. Changes in the coefficient of variation (CV) are percentage points (pp) across five retained runs per condition. A negative difference means less variation.}
\end{table*}

Eviction removed all cached pages of the reference file. With both logical CPUs available, a sequential read took 244.09\,ms after eviction and 34.71\,ms when the pages remained in memory. Eviction before database loading changed median Pebble time by just $-0.10$\%. The in-memory Snappy decoder also changed by $-0.10$\% (Table~\ref{tab:os-controls}). Clearing the cache had its largest effect on the benchmark that immediately read the evicted pages.

Pinning the entire Pebble driver and adapter to one logical CPU shortened the trace on 15 of 16 instances, by 5.62\% at the median (Holm-adjusted $p=0.0042$ across eight tests). Snappy's median changed by $-0.09$\%. Each guest's two logical CPUs were siblings on one core. We measured the effect of this placement on these two callers. Identifying which thread or handoff accounted for the Pebble difference would require a scheduler trace.

Using the original settings of two allowed logical CPUs and cache eviction, Pebble's median within-instance CV was 0.98\%, compared with 5.13\% across instance medians. For Snappy the corresponding values were 0.38\% and 1.53\%. The adjusted sign tests did not distinguish any of the four effects on within-instance CV from zero. Five runs per condition give limited precision for estimating variation. These results support \textbf{running both revisions on each instance and repeating the comparison on new instances} before attributing a 5\% timing difference to an upgrade. None of these instances allowed the guest to change CPU frequency.

\input{sections/clock-control}

%% file: sections/stability-rows.tex
\begin{tabular}{@{}llrr@{}}\toprule
Caller & Change to protocol & Time change (\%) & Change in CV (pp) \\ \midrule
Pebble & Evict cache, both CPUs & $-0.10\;[-0.83, +0.31]$ & $-0.03\;[-0.53, +0.35]$ \\
Pebble & Pin to one CPU, after eviction & $-5.62\;[-6.16, -5.18]$ & $+0.07\;[-0.38, +0.36]$ \\
Snappy & Evict cache, both CPUs & $-0.10\;[-0.25, +0.14]$ & $-0.15\;[-2.75, +1.95]$ \\
Snappy & Pin to one CPU, after eviction & $-0.09\;[-0.20, +0.45]$ & $-0.09\;[-0.45, +1.97]$ \\
\bottomrule\end{tabular}

%% file: sections/clock-control.tex
\paragraph{CPU frequency and timing variation.}
The original instances offered no guest control over CPU frequency. AWS lists \texttt{i3.8xlarge} as supporting guest control of processor performance states~\cite{ec2pstates}. On two such instances, Linux accepted requests for 1.6 and 2.3\,GHz, but hardware counters measured 2.30\,GHz at both settings. We excluded those instances before timing either workload.

We repeated the comparison on Intel \texttt{z1d.metal} servers. Each allocation ran the default policy, an explicit turbo policy, the nominal non-turbo frequency and a lower non-turbo frequency. We pinned both callers to the same logical CPU, used identical binaries and inputs, discarded the first cycle, and timed five fresh launches per caller per setting. We checked the hardware counters against a fixed computation whose checksum was known. Under default, nominal and low settings, active clocks measured approximately 4.0, 3.4 and 2.4\,GHz. The same 600 million dependent multiply/add iterations took 0.600, 0.706 and 1.000\,s, respectively, in the first two allocations. These timings independently confirmed that the requested frequencies took effect.

\begin{table*}[t]
\centering
\caption{Fixing the CPU at 3.4\,GHz increased runtime for both callers on bare metal.}
\label{tab:clock-control}
\input{sections/clock-rows}
\tablenote{The comparison uses the default policy and the nominal frequency with turbo disabled. CV columns show median per-allocation CVs. Paired change is the median within-allocation difference in percentage points. Lower CV counts allocations with less variation at the nominal setting. Time change is the median relative change.}
\end{table*}

All eight allocations completed all four settings, for 384 process launches and 320 retained timings. Holding the nominal 3.4\,GHz setting increased Pebble time by 16.1\% and Snappy time by 17.7\% (Table~\ref{tab:clock-control}). Dropping the target from 3.4 to 2.4\,GHz added a further 41.9\% and 41.7\%, respectively. \textbf{The nominal setting increased runtime without a consistent reduction in variability.} At nominal frequency, the median within-allocation CV difference was $+0.07$ percentage points for Pebble and $-0.09$ for Snappy. The prespecified sign tests gave Holm-adjusted $p=0.578$ for each.

Processor identifiers showed that the eight allocations used six physical servers across four availability zones. We combined repeated allocations of each server before repeating the sign tests. At the nominal frequency, Snappy's CV fell on all six servers (median $-0.08$ percentage points, adjusted $p=0.0625$). Pebble's fell on one of six (median $+0.09$, adjusted $p=0.219$). A small reduction in decoder variability remains plausible. On these bare-metal servers, fixing CPU frequency increased runtime for both workloads, while the evidence for more repeatable timings was inconclusive. These measurements used a different CPU and kernel from the original EC2 instances.

%% file: sections/clock-rows.tex
\begin{tabular}{@{}lrrrrr@{}}\toprule
Caller & CV at default (\%) & CV at nominal (\%) & Paired change (pp) & Lower CV & Time change (\%) \\ \midrule
Pebble & $0.13$ & $0.26$ & $+0.07$ & $2/8$ & $+16.1$ \\
Snappy & $0.25$ & $0.16$ & $-0.09$ & $6/8$ & $+17.7$ \\
\bottomrule\end{tabular}

%% file: sections/history-evidence.tex
\section{RQ1. How well do project descriptions identify upgrades that change a caller's running time?}
\label{sec:history}

We followed a million-operation workload of reads and updates across 4,060 revisions of four storage engines. The largest time reduction in the selected Badger revisions occurred at revision 1080, whose description emphasized the disk space occupied by its write-ahead log~\cite{badgerwal}. On an index of Bitcoin transaction outputs, applying 16 blocks took \textbf{74.8\% less time}. Looking up individual outputs and scanning the initial index each changed by less than 0.5\% (Table~\ref{tab:ledger}). The description identified a storage benefit but gave little indication of which operations would run faster.

\begin{figure*}[t]
\centering
\includegraphics[width=\textwidth]{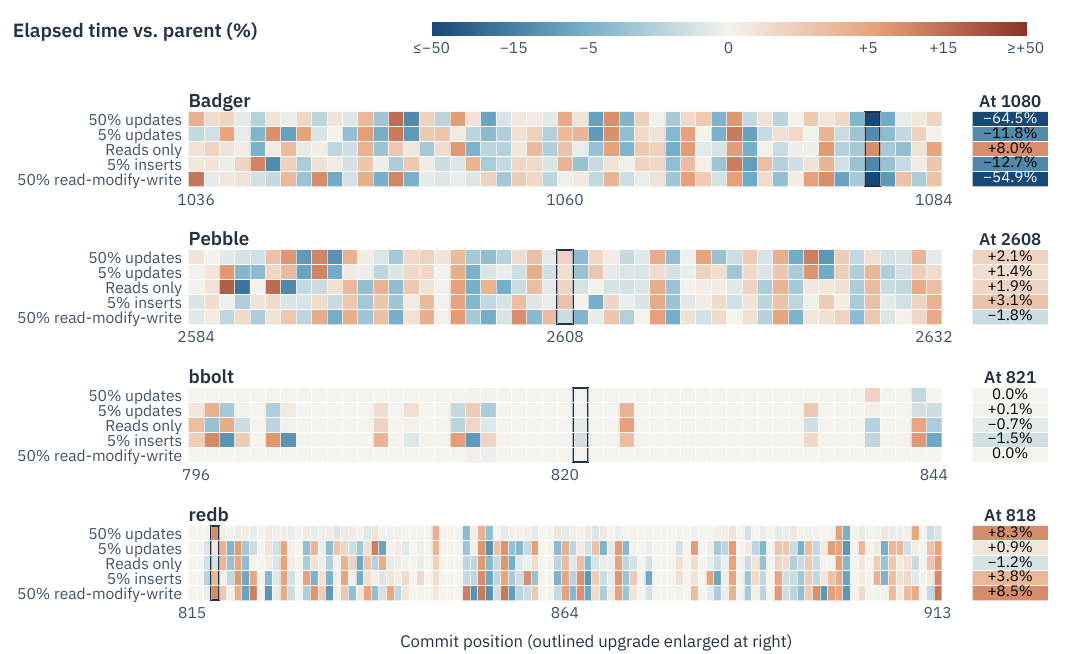}
\caption{Five storage workloads across adjacent upgrades. Badger 1080 saved the most time on write-heavy workloads.}
\Description{Five rows per engine show time changes at every adjacent revision. Badger 1080 is 64.5 percent shorter on the equal read/update workload and 8 percent longer on reads alone in this sweep.}
\label{fig:kv-history-map}
\end{figure*}

The timing change at Badger 1080 also depended on the proportion of writes. In our initial measurements, a workload with 5\% updates took 11.8\% less time and one with 50\% updates took 64.5\% less (Figure~\ref{fig:kv-history-map}). Running a new workload on the archived builds gave an intermediate reduction of 47.1\% at 20\% updates. Section~\ref{sec:data} examines how the write durability setting contributed to these differences.

\paragraph{Changes across storage workloads.}
Figure~\ref{fig:kv-history-map} shows the change in elapsed time from parent to child for five workloads across 246 upgrades. Of the 1,230 comparisons, 169 met the 1.05-fold threshold for follow-up. Elapsed time decreased in 76 and increased in 93. Because we use reciprocal thresholds, $1/1.05$ corresponds to 4.76\% less time and $1.05$ to 5\% more. At 1.025-fold, 427 comparisons qualified, and at 1.10-fold, 31 qualified. The choice of threshold depends on ordinary timing variation and the cost of a change to the caller.

\paragraph{Predictive value of commit titles.}
Before measuring performance, we identified commits whose titles described a speed, optimization or resource improvement. For generic merge titles we used the first substantive line of the message. We matched each commit with a nearby change in the same project whose message lacked the specified terms. Both workloads completed for 17 of 19 matched pairs, with eight workers per change. Each worker ran 1,048,576 single-key operations on 100,000 preloaded keys, under each of two workloads, one read-only and one with roughly equal numbers of reads and updates. Of the 34 commit--workload comparisons in each group, the median time fell in 13 for commits mentioning performance and 22 for the comparison commits. The median absolute changes were 0.25\% and 0.36\%, respectively. Across all 68 comparisons, none had all eight workers agree on direction. Seven workers agreed in two comparisons from the first group and none from the second.

For Pebble 4448, the author reported a 7.38\% geometric-mean reduction in the time for an internal skip-list seek on an Apple M1 Pro~\cite{pebble4448}. Our read-only workload took 5.3\% longer at the median, with five workers slower and three faster. For bbolt 992, seven workers ran the read-only workload faster, with a median reduction of 1.04\%, although the workload never called the consistency check named in the commit. Across the two workloads we tested, \textbf{commit titles that mentioned performance did not identify larger typical changes in elapsed time}.

\paragraph{Frequency in a separate sample of upgrades.}
We sampled 124 of 899 eligible pairs of adjacent revisions, stratifying by storage engine. For each upgrade we ran two workloads of one million operations each, one ingesting blocks and one reading vector postings. Our rule required at least a 1.05-fold change in the same direction for all four worker and seed combinations on either workload. None of the 124 upgrades met this criterion. Giving each eligible upgrade equal weight yields a conservative 95\% finite-population interval of 0--13.35\% for the fraction detectable by this rule. Detection was difficult near the threshold. When we imposed a 1.05-fold change on 36 earlier control comparisons, the rule detected only three in each direction.

%% file: sections/claim-evidence.tex
\section{RQ2. How much time does an optimized operation save on the complete workload?}
\label{sec:claim-evidence}

\paragraph{Savepoint restoration and transaction rollback.}
Two redb commits reported faster savepoint restoration, roughly fourfold at revision 871 and eightfold at revision 873~\cite{redbsave}. The reports gave no database size or transaction history. Our six storage workloads did not use savepoints, so we added one that saves the database state, commits writes, restores the savepoint and commits the restored state. We timed both the restore call and the complete rollback. Six configurations varied the initial database size, number of writes and writes per transaction. For each of two seeds, four worker blocks paired the old and new revisions in each configuration.

At revision 873 the restore call sped up by a factor of 283 to 709. The \textbf{complete rollback workload sped up in all six settings}, by factors of 1.53 to 15.83. Both measurements showed the largest gain when the database began with 16,384 records and the caller committed 128 writes in one transaction. At revision 871, the ratio of parent to child restore time ranged from 0.98 to 1.02 for the same workloads.

\paragraph{Iterator setup and a one-row transaction.}
Badger 1055 removed a redundant step when constructing a table iterator before rewinding it~\cite{badgeriter}. The \href{https://github.com/dgraph-io/badger/commit/74d24d88354ab2404d066927c9b4e5dff2dab314}{merge commit} reported a saving of roughly 90\,ms without specifying the number of calls. On a 4,096-row table, construction and rewind took 373.0\,ns per call before the change and 227.6\,ns after it across 16 paired workers, a saving of 14.56\,ms per 100,000 calls. A transaction that opened the iterator through the default public API and retrieved one row took 88.7 versus 88.3\,$\mu$s, a paired reduction of 0.41\%. Transaction setup and value retrieval limited the benefit to this caller.

\paragraph{Integer decoding and a complete column read.}
Parquet Go reported that a change reduced the time to decode 10,000 integers from 6.816 to 5.894\,$\mu$s on an Apple M4 Max~\cite{parquetint}. We reproduced the input distribution on x86 EC2 instances. With the project's original seed, the median times were 13.254 and 11.432\,$\mu$s. Across four seeds, decoding time fell by 13.8\%. All 16 instances exceeded the improvement threshold specified before testing. We then measured the time to open a file held in memory and read its 64-bit column across 16,384 rows. The parent revision took 3.366\,ms, and the complete read changed by \textbf{less than 0.01\%}. The read also requires looking up metadata, locating pages and assembling values. Our measurement establishes the overall effect for this file but does not distinguish the costs of those steps.

\paragraph{Iterator seeks in a sensor query.}
For LevelDB we reproduced the project's count of successful ordered seeks by including the random-seek phase reported in the original benchmark. Elapsed time fell by 2.99\% and key comparisons by 5.19\%, consistent with reusing the iterator's previous position~\cite{levelseek}. We then organized the same sensor readings by sensor and timestamp in 16\,KiB blocks. With a reused cursor, \textbf{fetching 32 successive minutes from one sensor took 26.9\% less time}. Fetching one minute from 32 sensors saved 0.7\%. When the caller created a cursor for each lookup, the two queries took 0.2\% and 0.5\% longer, respectively. Repeated seeks near the previous position gave the first query a larger relative gain than the original benchmark.

\paragraph{Write batching and key locality.}
redb 910 postponed page checksums until commit~\cite{redbcheck}. In the \href{https://github.com/cberner/redb/issues/603\#issuecomment-1581661175}{upstream experiment}, indexing 100,000 Bitcoin signet blocks with a 100\,GB cache took 34 minutes before and 29 minutes 22 seconds after the change, a 13.6\% reduction. Our workload of single-key reads and updates took 0.36\% longer across 12 hosts. On a database of 262,144 records, 1,024 strided 256-byte writes with immediate durability took 0.05\% longer with one write per transaction and 26.2\% longer in one batch, over eight paired worker blocks per condition.

redb 912 gave internal tree pages priority in the cache and reported approximately 30\% better performance on cache-constrained writes~\cite{redbcache}. With a 2\,MiB cache, uniform updates to 524,288 records generated 8.0\% fewer read system calls yet took 1.0\% longer on 16 paired workers. Directing 95\% of updates to a small subset of a 131,072-record database with the same cache budget cut elapsed time by 14.5\%, with all eight workers faster. The cache budget alone therefore gave little indication of the benefit for these two access patterns.

%% file: sections/callers.tex
\section{RQ3. Why can the same upgrade speed up one workload and slow another?}
\label{sec:data}

\subsection{Sender and receiver costs}

\paragraph{Protobuf encoding and decoding.}
From Protobuf v1.31.0 to v1.32.0, encoding a 128-coordinate image descriptor took 7.9\% longer and decoding it took 31.1\% less time (Table~\ref{tab:endpoints}). We compared all 27 adjacent pairs among the 28 first-parent commits. Patch \texttt{86bdc47} reserved space for a list before decoding~\cite{protorepeated}. Relative to its parent, it reduced memory allocation from 1,192 to 688 bytes per decoded message. Decoding took 28.9\% less time and encoding took 7.5\% less. The \textbf{largest encoding slowdown occurred at a different commit}, \texttt{6d0a5db}, where encoding took 9.2\% longer. This distinction matters to a maintainer considering whether to apply the decoding patch to an earlier release.

\paragraph{HTTP/2 connection reuse.}
HPACK compresses HTTP/2 headers by letting the sender refer to fields already in a connection's compression table. In 2017, Go replaced a linear search of this table with an index that the receiver also had to maintain~\cite{hpacklookup}. On a reused connection, the sender spent less time encoding each request and the receiver spent more time decoding it (Table~\ref{tab:endpoints}). We used the same request sequences for both revisions and supplied identical bytes to the two decoders. Both effects exceeded the prespecified threshold on all 16 instances ($p=0.0000153$ for the joint test). When the sender created \textbf{a fresh encoder for each request}, encoding instead took 18.6\% longer. The benefit to the sender therefore depended on connection reuse.

A 2022 patch reduced the cost of encoding a header string directly. When repeated requests were grouped together, more fields could be found in the table and send time fell by 3\%. Shuffling the same requests increased the reduction to 13\%, and disabling the table increased it to 27\%. A 2026 patch deferred allocating certain lookup tables until the encoder needed them~\cite{hpacklazy}. After 32 requests the idle receiver retained 5,024 bytes, down from 10,744, and decoding shuffled requests took 29\% less time. Each comparison uses the parent of the corresponding patch.

\begin{figure*}[t]
\centering
\includegraphics[width=\textwidth]{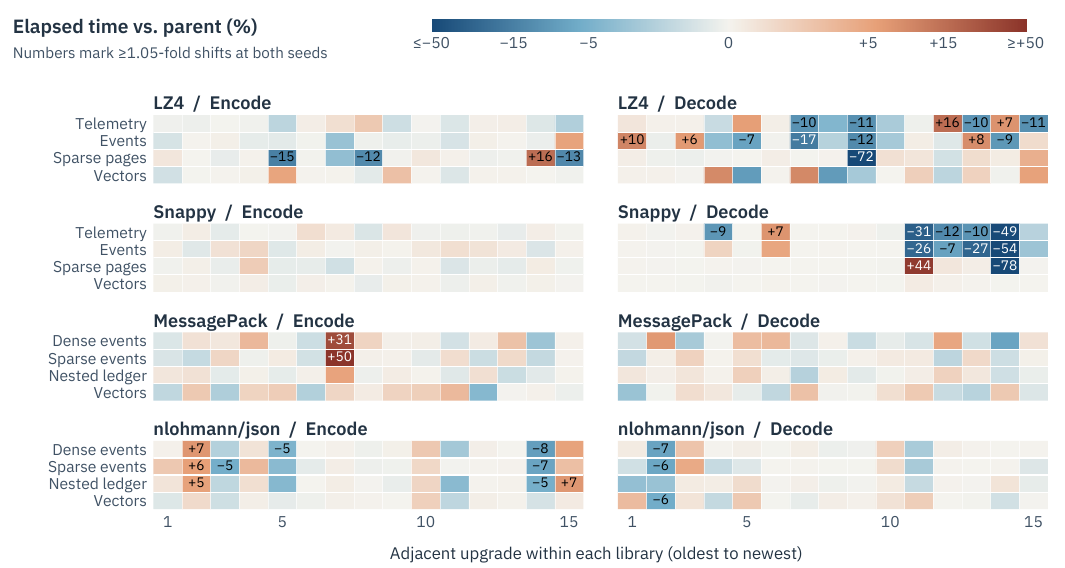}
\caption{Encoding and decoding across four codec histories. One Snappy upgrade sped up telemetry decoding and slowed sparse-page decoding.}
\Description{LZ4 and Snappy have upgrades with opposite colors in their decode columns. At Snappy upgrade 11, telemetry takes 31 percent less time and sparse pages take 44 percent more time. MessagePack changes concentrate in encoding.}
\label{fig:codec-history-map}
\end{figure*}

\begin{table*}[t]
\centering
\caption{Sender and receiver costs for HPACK and Protobuf upgrades.}
\label{tab:endpoints}
\begin{tabular}{@{}lll@{}}
\toprule Upgrade & Sender & Receiver \\
\midrule
HPACK table lookup, patch vs. parent & 2,046 to 1,218 ns/request ($-40.4$\%) & 763 to 1,203 ns/request ($+57.6$\%) \\
Protobuf v1.31 to v1.32 & $+7.9$\% encoding & $-31.1$\% decoding \\
Protobuf preallocation patch vs. parent & $-7.5$\% encoding & $-28.9$\% decoding \\
\bottomrule
\end{tabular}
\tablenote{HPACK times one complete header block on a reused connection, with two new seeded request sequences on each of 16 fresh instances. Protobuf uses a 128-coordinate floating-point image descriptor. Percentages compare elapsed time with the earlier implementation.}
\end{table*}

\subsection{The data determine which implementation runs}

\paragraph{Variation across codec inputs.}
Figure~\ref{fig:codec-history-map} compares 15 consecutive upgrades per library on four inputs for both encoding and decoding. Color gives the percentage change in elapsed time, combining the two seed estimates with equal weight on the log scale. A cell shows a number when both seeds give at least a 1.05-fold change in the same direction. Of 480 comparisons, 30 met that threshold for shorter times and 14 for longer times. Changing the threshold to 1.025-fold or 1.10-fold gave 83 or 21 comparisons, respectively. One MessagePack release slowed encoding for two inputs, while none of its decoding changes reached the threshold. Snappy commit \texttt{4024363} reduced decoding time for telemetry and event records but increased it for sparse pages.

\paragraph{Decoding logs and partly empty pages.}
We compared three decoder upgrades on short telemetry records, larger event logs and storage pages containing long sequences of zeros. Each of 16 EC2 workers ran both revisions on four fixed seeds with eight records per seed. For each upgrade, both decoders received the same compressed records from the older revision's encoder. Each benchmark checked the decoded bytes against the original records before timing repeated calls to decode one record in memory.

\begin{table}[t]
\centering
\caption{Successive LZ4 releases reversed which log input decoded faster.}
\label{tab:matched-lz4}
\begin{tabular}{@{}llrrr@{}}\toprule
Upgrade to & Input & Before & After & Change \\ \midrule
v1.9.4 & Telemetry & 0.195 & 0.177 & $-9.6$\% \\
v1.9.4 & Events & 9.33 & 10.11 & $+8.3$\% \\
v1.9.4 & Half-zero page & 8.16 & 8.30 & $+1.5$\% \\
v1.10.0 & Telemetry & 0.177 & 0.193 & $+9.2$\% \\
v1.10.0 & Events & 10.10 & 9.20 & $-8.9$\% \\
v1.10.0 & Half-zero page & 8.32 & 8.28 & $-0.1$\% \\
\bottomrule\end{tabular}
\tablenote{Before and After give median microseconds per record across 16 workers. Change summarizes within-worker ratios across four seeds. The starting release is v1.9.3.}
\end{table}

LZ4 v1.9.4 decoded telemetry records faster and event records more slowly. The next release reversed both effects (Table~\ref{tab:matched-lz4}). All 16 workers agreed on the direction of change for each log comparison. Decoding pages containing half zeros took longer on 14 of 16 workers at v1.9.4. At v1.10.0, it took longer on eight and less time on eight. On the same workers, Snappy's first assembly decoder reduced time by 31.5\% for telemetry and 26.6\% for events, while page decoding took 44.0\% longer~\cite{snappyasm}.

An earlier preregistered experiment found a 31.5\% reduction for Snappy telemetry and a 43.8\% increase for sparse pages. Its three joint decoder tests met their criteria on 16 new instances (Holm-adjusted $p=0.0000458$ each). Here we tested all inputs on all upgrades using the same four seeds on new workers. We report the LZ4 results for sparse pages descriptively because these comparisons fell outside the preregistered tests. The 1 and 64\,KiB logs came from the same generator. Each partly empty page comprised 128\,KiB of zeros followed by 128\,KiB of pseudorandom bytes. The inputs differed in both size and content.

\begin{table}[t]
\centering
\caption{RoaringBitmap intersection costs depend on ID layout and the number of matches in a shard.}
\label{tab:postings}
\begin{tabular}{@{}lrr@{}}
\toprule
\multicolumn{3}{@{}l}{\textbf{Time per query at v2.32.1} ($\mu$s)} \\
ID layout & Return IDs & Count only \\
\midrule
Scattered & 155.5 & 138.5 \\
Runs of 256 & 3.88 & 0.586 \\
Dense shard & 3.86 & 0.126 \\
\addlinespace
\multicolumn{3}{@{}l}{\textbf{Patch effect on time to return IDs} (\% vs. parent)} \\
Matching IDs & VBMI2 enabled & VBMI2 disabled \\
\midrule
4,095 & $-71.35$ & $-0.06$ \\
4,096 & $-71.34$ & $-0.06$ \\
4,097 & $+0.59$ & $+0.30$ \\
\bottomrule
\end{tabular}
\end{table}

\paragraph{Copy distance in compressed pages.}
Snappy encodes a repeated sequence by specifying how many bytes to copy and how far back to find them in the decoded output. A distance of one byte can reproduce a long run of zeros. To isolate the effect of distance, we encoded each 256\,KiB page twice. Both compressed pages occupied 137,225 bytes and had the same literal bytes, instruction positions, 64-byte copy lengths and decoded output. Changing only the copy distance from 64 bytes to one byte moved the upgrade from \textbf{28.5\% less decoding time to 46.9\% more}. On all 16 instances, the difference between the two upgrade effects exceeded the prespecified threshold. Copy distance alone was therefore sufficient to reverse the result in this experiment~\cite{snappyasm}.

\paragraph{Layout of matching document identifiers.}
A posting list identifies the documents containing a search term. Two lists can have the same lengths and overlap even when their matching identifiers are arranged differently. At RoaringBitmap v2.32.1, each input contained 16,384 IDs and 4,096 matched. Table~\ref{tab:postings} reports the geometric mean of two seed-specific medians, each taken over four workers. Returning the matches took 155.5\,$\mu$s for scattered IDs and 3.88\,$\mu$s for runs of 256 consecutive IDs. From v2.29.0 to v2.30.0, returning the matches in one dense shard took 72.7\% less time, while counting the same matches took 0.1\% less.

Within a 16-bit range of IDs (a shard), RoaringBitmap can store an intersection as an array or a bitmap. The lower half of Table~\ref{tab:postings} gives the median effect of the patch across 16 workers. At 4,096 matches the optimized conversion built the array in 4.14\,$\mu$s, down from 14.55\,$\mu$s~\cite{roaringvector}. \textbf{Adding one matching ID selected the bitmap representation}, and elapsed time increased by 0.6\%. Disabling the processor's VBMI2 instructions at 4,096 matches also removed the benefit (new-to-old time ratio 0.9994). Thus both the number of matches and the instructions available on the processor determined whether the optimization ran.

\paragraph{Memory use and encoded record size.}
Two cache policies keep the keys of recently evicted records. Their history entries reserved an empty value slot of the same type as a live record. Using 169,012 requests derived from Bitcoin output scripts, we measured the cost of that slot~\cite{lrughosts}. At 2,048 keys, removing the slot saved 256\,KiB in a two-queue cache and 512\,KiB in an adaptive replacement cache when each entry held a 256-byte record. Time per request fell 8.5\% and 12.2\%, respectively. With pointers to records already in memory, both heap savings were zero. Identical request and hit sequences let us attribute the different memory outcomes to the space reserved per evicted key.

In FlatBuffers, a message with four populated scalar fields occupied 96 bytes in a schema with 32 scalar slots and an unused vector slot. After a change that trimmed the table of field offsets, messages whose last populated field was in slot 7, 15 or 31 occupied 44, 60 or 92 bytes, respectively. The corresponding times to encode a message fell by 43\%, 31\% and 2\%. The position of the last field therefore affected both message size and encoding time even when the schema and number of populated fields were fixed.

\subsection{Write durability and storage performance}

\begin{table*}[t]
\centering
\caption{Time to update or read a Bitcoin output index after three storage upgrades.}
\label{tab:ledger}
\begin{tabular}{@{}lrrr@{}}
\toprule Work on the index & Badger 1080 & Pebble 2592 & redb 818 \\
\midrule
Apply the block transactions in order & $-74.8$\% & $-0.4$\% & $+5.6$\% \\
Look up the referenced outputs in the starting index & $-0.3$\% & $-0.1$\% & $+1.0$\% \\
Read every output in the starting index & $+0.4$\% & $-0.4$\% & $+0.6$\% \\
\bottomrule
\end{tabular}
\tablenote{Each entry is the median paired change in elapsed time across four EC2 instances using the same Bitcoin data. Negative values mean less time. Reads use the starting snapshot. Updates advance it by 16 blocks.}
\end{table*}

A Bitcoin output index records which transaction outputs remain available to spend. We verified the block hashes and transaction Merkle roots for blocks 600000--600031~\cite{bitcoinformat}. The first 16 blocks supplied an initial index of 69,695 unspent outputs. The next 16 created 74,939 outputs and spent 36,147 already in the index. Another 35,408 inputs referred to outputs from earlier blocks, outside the replay. Table~\ref{tab:ledger} compares the cost of applying the new blocks with the cost of looking up or scanning outputs in the initial index.

We examined the Badger 1080 timing change separately on 12 workers using two synthetic workloads. The workload with equal proportions of reads and updates took 66.5\% less time, while reads alone took 0.5\% longer. The log redesign also changed the default from synchronous to asynchronous writes, raising the possibility that part of the time saving came from acknowledging writes earlier~\cite{badgerwal}.

We repeated the mixed workload on 16 workers to isolate the change in defaults. With historical defaults, it took 122.90\,s on the parent and 41.49\,s on the child, a 66.2\% paired reduction. Disabling synchronous writes on both revisions gave 43.36 and 41.32\,s, a 4.3\% reduction. Most of the gain under historical defaults came with \textbf{an earlier acknowledgement to the caller}. An application requiring synchronous writes needs a comparison that preserves that guarantee.

After redb changed how it frees pages~\cite{redbpages}, the million-operation mixed workload took 8.1\% longer, with increases of 7.7--8.6\% across 12 workers. The read-only workload took 0.7\% less time. Starting from one million records, the mixed workload still took 5.8\% longer (pointwise interval 1.9--8.0\%). For a different redb change, deferring checksums, the mixed workload on 100,000 records took 0.36\% longer, with an interval spanning a 0.13\% reduction to a 5.69\% increase. The page-freeing slowdown repeated across workers and database sizes. The checksum estimate leaves the direction of the effect uncertain for this caller.

%% file: sections/implications.tex
\section{Interpreting benchmark results for an upgrade}

\paragraph{Confirming a suspected slowdown.}
An unusually long run identifies a revision worth investigating. The archived records identify the build, input and trial that produced it. Running the revision and its parent on the same worker controls for differences between machines. The next step is to \textbf{repeat that comparison on new workers}. For Pebble, all three of the largest apparent slowdowns fell below 0.5\% in magnitude when we repeated the measurements (Section~\ref{sec:stability}).

\paragraph{Matching the caller's requirements.}
For an HTTP/2 proxy, a representative benchmark preserves connection lifetime and the pattern of requests. For a search index, it preserves the distribution of document IDs and distinguishes returning a list of matches from counting them. In approximate search, recall against an exact search result measures what the caller receives at a given latency. For a storage engine, the comparison also depends on \textbf{when a write may be acknowledged}.

\paragraph{Scope and limitations.}
Our estimates apply to \textbf{the revisions, adapters, inputs and machines tested}. Timing a library call isolates work that may occupy little of an application's running time. The storage driver also times communication and validation. Distinct EC2 instances can share a physical server. We selected some revision ranges to investigate known changes, which limits estimates of their frequency elsewhere. Release comparisons combine the effects of several commits. The matched study selected commits by words in their descriptions. The classification of the full descriptions awaits independent human review. Where exact reproduction was impossible, we identify the original configuration and the one we tested.

%% file: sections/related.tex
\section{Related Work}

\paragraph{Continuous and historical benchmarking.}
Grambow et al. replayed a million-operation YCSB workload at 465 Cassandra commits to evaluate continuous benchmarking in a build pipeline~\cite{continuous}. MongoDB uses change-point detection to send engineers suspected regressions for investigation~\cite{mongo}. CockroachDB compares old and new builds on the same machine for each pull request and runs a wider microbenchmark suite weekly~\cite{cockroachci}.

Airspeed Velocity supports retrospective benchmarks and caches builds~\cite{asv}. \systemname{} archives the adapter with the engine (Figure~\ref{fig:adapters}). A new workload can vary the write fraction while \textbf{preserving the revision's transaction policy}.

\paragraph{Comparable database workloads.}
YCSB bindings let a common driver submit workloads to different databases~\cite{ycsb}. BenchFoundry separates the replay of distributed request sequences from the storage implementation~\cite{benchfoundry}. DBbench uses wrappers to expose embedded engines to a common benchmark~\cite{dbbench}. \systemname{} applies this principle across revisions of the same library. Forge maintains the adapter as the library changes, allowing a caller to repeat the same operations on earlier releases (Figure~\ref{fig:forge}).

Atikoglu et al. characterized five production uses of Memcached. Cao et al. found differences in key access and reuse across three RocksDB workloads at Facebook~\cite{atikoglu,cao}. In our redb experiments, an upgrade reduced time for concentrated updates on a smaller database and increased time for uniformly distributed updates on a larger one. Both workloads had the same cache budget.

\paragraph{Versions and configurations.}
Mühlbauer et al. study versions and configurations together to locate changes that affect particular options~\cite{variants}. Kaltenecker et al. examine how the performance effects of those options evolve. Lesoil et al. show that the performance trend observed across MongoDB versions depends on the workload and hardware~\cite{evolution,lesoil}. In Badger, an upgrade changed the default write policy. Comparing historical defaults estimates the effect on callers that accept those defaults. Holding the policy fixed estimates the effect for callers that retain the same durability requirement.

\paragraph{Microbenchmarks and application performance.}
Grambow et al. compared the functions exercised by applications and microbenchmarks to identify gaps and redundant tests~\cite{callgraphs}. Across 180 commits of two time-series databases, selected microbenchmarks detected some changes in application performance and produced false alarms for others~\cite{proxy}. Even when both benchmarks exercise the optimized function, \textbf{the application may save little time}. In Parquet we measured both the integer decoder and the complete column read that used it. Bakhshalipour and Gibbons similarly measured individual kernels and complete robotic applications~\cite{rowild}.

Coz estimates how much a program would benefit if selected code ran faster by simulating a local speedup and observing progress elsewhere in the program~\cite{coz}. An actual patch can also introduce new work. In HPACK, the receiver had to maintain the index that accelerated the sender's lookup. Running both revisions measured the cost to each role. Sun and Kan found that developer benchmarks often omitted the operation or input needed to reproduce confirmed database regressions~\cite{kernels}. Our consecutive revision comparisons also cover changes whose authors reported an improvement or made no performance claim.

\paragraph{Measurement on shared infrastructure.}
Kalibera and Jones distinguish sources of variation at different levels of repetition when estimating benchmark uncertainty~\cite{kalibera}. Laaber et al. quantify variation in cloud benchmarks. Duet Benchmarking runs two treatments concurrently on the same host so that both experience shared disturbances~\cite{cloudnoise,duet}. We run the two revisions sequentially on each worker because concurrent writes would compete for local storage. To test whether an upgrade affects two workloads differently, the same worker measures both workloads on both revisions and contributes one estimate of that difference.

%% file: sections/conclusion.tex
\section{Conclusion}
In the matched storage study, the typical change in single-key read and update time was similar whether or not the commit title mentioned performance. Yet a Badger change described in terms of disk usage cut the time to apply 16 Bitcoin blocks by 74.8\%. Even for documented optimizations, \textbf{the benefit depended on how the application used the operation}. Parquet's 13.8\% reduction in integer decoding time changed a complete column read by less than 0.01\%. In redb, faster savepoint restoration reduced rollback time in all six settings. In LevelDB, a query for successive readings from one sensor gained more in relative terms than the original seek benchmark.

Archiving builds with their adapters lets maintainers \textbf{revisit both the workload and the upgrade}. We ran a new update mix on 196 archived storage executables. Holding Badger's write policy fixed showed how much of the gain under historical defaults depended on durability. In Protobuf, the largest encoding slowdown occurred at a different commit from the patch that accelerated decoding. A maintainer can use these comparisons to recommend a release for a particular workload or select a patch for an older release.
\label{sec:endtechnical}